# Information geometry for training-free screening and retraining-free pruning of optical neural networks

**Jingkai Song,[a,†] Yichi Zhang,[a,†] Qisheng Yang,[b,†,*] Guochang Lin,[c] Xiaoxuan Wu,[d] Mingyuan Li,[b] Qianqian Zhang,[e] Yang Xu,[e,*] Yi Yang,[a,*] and Tian-Ling Ren[a,*]**

[a]Tsinghua University, School of Integrated Circuits & Beijing National Research Center for Information Science and Technology (BNRist), Beijing, China

[b]Hunan University, College of Semiconductors (College of Integrated Circuits), Changsha, China

[c]Tsinghua University, Department of Mathematical Sciences, Beijing, China

[d]PhotoCore Technology Co., Ltd., Beijing, China

[e]Zhejiang University, College of Integrated Circuits, ZJU-HIC, Hangzhou, China

**Abstract**. The performance of an optical neural network (ONN) is set not only by its trained parameters but also by its physical configuration—the number, size, and arrangement of its optical elements. Because the capacity of a configuration becomes known only after costly full-wave training, configurations are still chosen largely by trial and error. Here, we present Information-geometric Design Exploration and Assessment (IDEA), a framework that uses the Fisher information of the ONN output distribution to guide design both before and after training. Before training, the effective dimension of the Fisher spectrum quantifies how many distinguishable output responses a configuration supports, so that candidate configurations can be ranked without being trained. After training, pixel-level Fisher scores locate redundant elements that can be physically removed without retraining. In metasurface-based scattering ONNs, effective dimension anticipates how trained accuracy depends on pixel size and parameter count, including the onset of diminishing returns, at less than 5% of the runtime of one training epoch. At a 30% pruning ratio, Fisher-guided pruning retains 90% Iris classification accuracy, compared with 55% for random pruning. Fabricated silicon photonic classifiers, including pruned devices, validate both stages experimentally. IDEA thus shifts ONN design from train-and-compare toward assess-then-train.

**Keywords**: optical neural networks; optical computing; information geometry; Fisher information; effective dimension; network pruning.

† These authors contributed equally to this work.

* Tian-Ling Ren**,** E-mail: RenTL@tsinghua.edu.cn

# 1 Introduction

Rapid advances in artificial intelligence (AI), particularly generative AI and large language models, have driven exponential growth in computational demand,[1–4] straining the power consumption, bandwidth, and scalability of conventional silicon electronics.[2,5–6] Physical neural networks (PNNs) offer an alternative: rather than emulating neural computation in digital logic, they harness the intrinsic dynamics of trainable physical systems to compute [Fig. 1(a)].[7] Among candidate platforms, optical neural networks (ONNs) stand out.[8] By exploiting interference, diffraction, reflection, and refraction to process information [Fig. 1(b)], ONNs offer intrinsic advantages in parallelism, latency, and energy efficiency[9–25] and have been applied to visual processing,[10–13] neural network acceleration,[14–19] mathematical operations,[20–22] and signal processing.[24,26–28] Accordingly, diverse ONN architectures have emerged, based on optical interference,[15] diffraction,[10] and scattering.[29]

Most ONN research has focused on training, that is, on how to optimize the parameters of a preselected physical configuration efficiently and accurately.[30–32] Yet performance is equally constrained by the physical configuration itself, which fixes the geometry and architecture of the network. These choices govern how light propagates and couples, bound the set of realizable input–output transformations, and thereby limit both computational capacity and trained task performance. For free-space diffractive ONNs, previous studies have clarified the roles of depth, neuron count, and interlayer spacing. Mengu et al. showed that additional diffractive layers improve classification accuracy, diffraction efficiency, and output signal contrast, whereas reduced interlayer spacing restricts optical connectivity and degrades inference.[33] Kulce et al. related depth and neuron count to the space of realizable linear transformations, showing that a wider single-layer network can underperform a multilayer network despite containing more trainable neurons,[34] and that distributing a fixed neuron budget across multiple layers improves transformation accuracy and diffraction efficiency.[35] These insights, however, are specific to free-space diffractive networks and do not resolve how finer geometric features, such as the size and spatial distribution of the optical modulation elements, shape performance. More fundamentally, the field lacks a general, quantitative measure that links a physical configuration to its computational capacity before training. Without such a measure, the capacity of a candidate configuration is revealed only after it has been fully trained. Parameter count, the most readily available proxy, is unreliable: because optical propagation couples the trainable elements, additional parameters need not provide additional independent responses.

Here, we close this gap with Information-geometric Design Exploration and Assessment (IDEA), a framework that treats an ONN as a statistical model and uses a single object, its Fisher information, to answer two design questions: which physical configuration is worth training, and which parts of a trained structure can be removed. Casting the ONN input–output response as a conditional probability distribution, the Fisher information quantifies how distinguishably the output changes as the physical parameters vary. Its spectrum yields an effective dimension that counts the independent, distinguishable response directions available to a configuration, that is, its usable degrees of freedom, whereas its diagonal entries assign an importance score to every physical element. We apply IDEA to metasurface-based scattering ONNs for Iris[36] and MNIST[37] classification. Before training, effective dimension reveals that capacity depends jointly on pixel size and parameter count, varying nonmonotonically with the former and saturating with the latter; the trained Iris classifiers subsequently follow the same trends. A complete assessment costs less than 5% of the runtime of a single training epoch. After training, Fisher-guided pruning retains accuracy far better than random pruning: at a 30% pruning ratio, the Iris classifier retains 90% accuracy, compared with 55% for random pruning [Fig. 4(c)]. Finally, we fabricate the IDEA-selected configuration, together with Fisher-pruned variants, as silicon photonic chips and validate both stages experimentally. By making capacity assessable before training, IDEA shifts ONN design from train-and-compare toward assess-then-train and provides quantitative insight into how physical configurations shape the computational capacity of optical hardware.

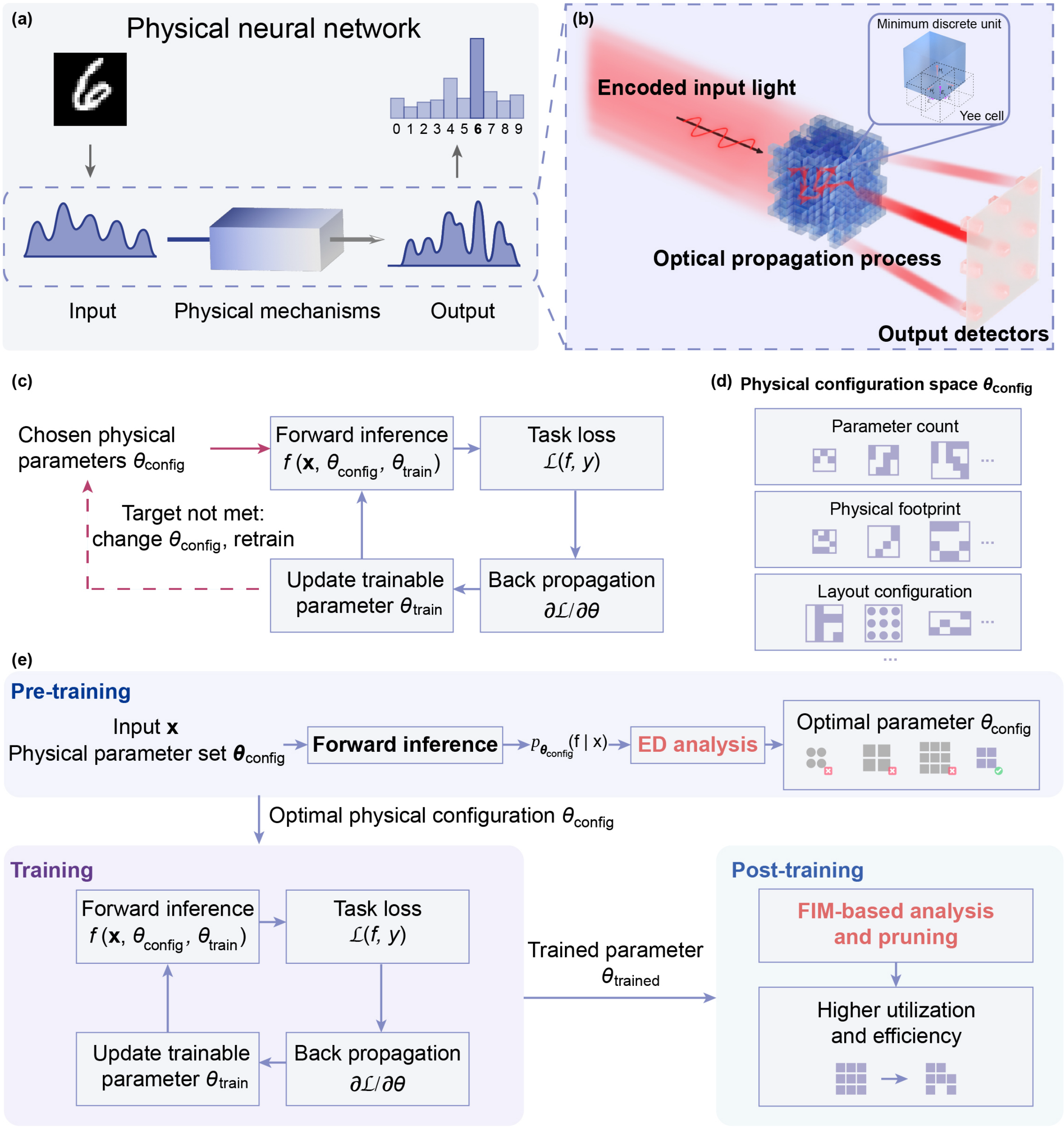

**Fig. 1** Physical neural networks and the IDEA framework: from train-and-compare to assess-then-train. (a) Principle of physical neural networks. (b) Principle of optical neural networks: light propagates through the design region to an array of detectors; the inset shows a Yee cell used to discretize the electromagnetic fields. (c) Conventional train-and-compare workflow, in which gradient-based training is performed within a preselected physical configuration. (d) Design space of ONN physical configurations. (e) IDEA workflow: effective-dimension-based (ED)

configuration screening before training, training of the selected configuration, and Fisher-information-matrix (FIM)-based physical pruning after training.

# 2 Results

## 2.1 *From train-and-compare to assess-then-train*

Figure 1(c) illustrates the prevailing ONN design workflow. Physical hyperparameters, including the dimensions of the modulation elements, the extent of the design region, and the number of trainable elements, are fixed first,[38] and the trainable parameters are then optimized within this configuration using gradient-based methods.[30–31,39–40] If the trained network meets the target validation performance, the design is retained; otherwise, the configuration is modified and the network is retrained.

This train-and-compare loop faces two compounding challenges. First, each training run is expensive. Unlike conventional artificial neural networks (ANNs), which benefit from efficient tensor operations and mature hardware and software, ONNs trained on high-fidelity physical models require an optical or electromagnetic simulation for every forward pass[41] and a sensitivity calculation, by automatic differentiation,[42] adjoint methods,[40,43] or related approaches, for every backward pass. Second, the design space is vast. Physical configurations involve many coupled choices, so ONNs designed for the same task can differ in parameter count, physical footprint, and spatial layout [Fig. 1(d)]. Evaluating many candidates by full training therefore quickly becomes prohibitively expensive.

IDEA [Fig. 1(e)] breaks this loop by assessing configurations before training and simplifying structures after training, both through the Fisher information. Before training, we evaluate the effective dimension of each candidate configuration under identical input sampling and evaluation conditions to estimate its effective model capacity, so that only the most promising designs need to be trained to convergence. After training, the Fisher information quantifies how parameter perturbations locally affect the output distribution, yielding an importance score for every parameter. Parameters with low scores are pruned first, removing redundant design degrees of freedom with limited performance loss. Together, the two stages reduce the computational cost of ONN design and lower fabrication overhead through structural simplification.

## *2.2 Effective dimension as a training-free capacity measure*

Before training, IDEA uses the Fisher-based effective dimension as a proxy for the effective model capacity of an ONN. Rooted in statistical learning and information geometry,[44] this measure combines the input distribution with the sensitivity of the model outputs to parameter variations to quantify statistical distinguishability at a specified resolution.[45–47] It is computationally tractable, is sensitive to the data distribution, and has been used to compare the capacity of classical and quantum machine-learning models.[46,47] Supplementary Note 1 provides the detailed formulation within the framework of information geometry. To our knowledge, effective dimension has not previously been applied to classical ONNs or used to select their physical fabrication parameters before training. We adapt it by linking the physical configuration and the trainable material variables to conditional output distributions, so that optical propagation and coupling are built into the assessment; its relation to trained task performance is evaluated in Sec. 2.3.

Let $a$ denote the physical configuration, which is held fixed during training and comprises the dimensions of the design region, the size and spatial arrangement of the design units, and the positions of the input and output ports. For a given configuration, $\theta \in \Theta_a \subseteq \mathbb{R}^{d_a}$ is the parameter vector containing $d_a$ trainable variables, here the permittivities of the individual design units. Thus, $a$ specifies the geometry and propagation conditions, whereas $\theta$ describes the adjustable material distribution. All sensitivities are evaluated with respect to $\theta$ under a consistent permittivity parameterization.

For an input $x$, its features are encoded into the optical sources, and a differentiable wave model computes the response at each output port. Denoting the scalar field at detector $k$ and time step $t$ by $u_k^{(t)}(x; \theta, a)$, we define the accumulated intensity and the corresponding class probability as

$$P_k(x;\, \theta, a) = \sum_{t=1}^{T} \left| u_k^{(t)}(x;\, \theta, a) \right|^2,$$

$$p_a(k \mid x;\, \theta) = \frac{P_k(x;\, \theta, a)}{\sum_{\ell=1}^{C} P_\ell(x;\, \theta, a)}. \tag{1}$$

Here, $C$ is the number of output classes, and $T$ is the number of time steps included in the intensity readout. This construction recasts deterministic wave propagation as a conditional probabilistic model with joint distribution $p_a(x, k;\, \theta) = p(x) p_a(k \mid x;\, \theta)$, where the input distribution $p(x)$ is independent of the trainable parameters. Input encoding, material distribution, propagation-mediated coupling, and output port positions therefore jointly determine the statistical response.

For a given configuration $a$, we evaluate the ONN at an untrained parameter state $\theta$ to obtain the output probabilities $p_a(k \mid x_b; \theta)$. The gradient of the log output probability, $g_{bk} = \nabla_\theta \log p_a(k \mid x_b; \theta)$, then measures the relative change in each probability under a small parameter perturbation. Because these gradients propagate through the full computational chain, from material mapping and optical propagation to output readout, they encode the physics of the specific configuration.

Aggregating these sensitivities over the evaluation inputs and output classes yields the Fisher information matrix:[44]

$$F_{a,B}(\theta) = \frac{1}{B} \sum_{b=1}^{B} \sum_{k=1}^{C} p_a(k \mid x_b; \theta) \, g_{bk} {g_{bk}}^{\mathrm{T}} \tag{2}$$

where $B$ is the number of evaluation inputs and $C$ is the number of output classes. Equation (2) weights the gradient outer products by the predicted class probabilities and averages them over the inputs, thereby characterizing the local output sensitivity under the evaluation data. Its diagonal entries describe the sensitivities of individual parameters, whereas its off-diagonal entries capture the coupling between parameter-induced output changes. Because the sum runs over all predicted classes, the calculation requires evaluation inputs but no ground-truth labels.

Individual sensitivities, however, do not reveal how many independent response directions the network can access: different parameters can induce similar output changes, so a larger parameter count need not provide more independent responses.[48] We therefore turn to the Fisher eigenspectrum. Each eigenvector describes a joint parameter perturbation, and a larger eigenvalue indicates that the output probabilities respond more strongly along the corresponding eigendirection for the evaluated inputs.[44,49]

Effective dimension condenses the contributions of these response directions into a single number.[45–47] For each initialization, we normalize the Fisher matrix by its trace and compute the effective-dimension estimate from its eigenvalues:

$$\hat{F} = \frac{d_a}{\operatorname{tr} F_{a,B}(\theta)} F_{a,B}(\theta),$$

$$D_{\mathrm{eff}}^{(1)}(a) = \frac{\sum_{j=1}^{d_a} \log(1 + \alpha \lambda_j)}{\log \alpha} \tag{3}$$

where $d_a$ is the number of trainable parameters, $\lambda_j$ is an eigenvalue of $\hat{F}$, and we assume $\operatorname{tr} F_{a,B}(\theta) > 0$. The scale parameter $\alpha = \frac{\gamma n}{2\pi \log n} > 1$ is held fixed across configurations; $n$ sets the assessment resolution and is distinct from the number of evaluation inputs $B$.

Effective dimension measures how sensitivity is distributed across independent response directions. Weakly responsive directions contribute little, whereas directions that produce distinguishable output changes contribute more. Because trace normalization removes the overall sensitivity magnitude, the assessment depends on the shape of the Fisher spectrum rather than on its scale; at a fixed parameter count, sensitivity spread across more independent directions yields a larger effective dimension. The physical configuration $a$ determines the geometry and propagation conditions, so changing $a$ alters optical propagation and coupling and can reshape the Fisher spectrum. Effective dimension therefore quantifies the usable degrees of freedom that a physical configuration affords, as distinct from its nominal parameter count. We use it as a proxy for effective model capacity and test its correspondence with trained task performance in Sec. 2.3. The assessment requires only forward propagation and reverse-mode automatic differentiation[42] to obtain output sensitivities at untrained parameter states. We compute the effective-dimension estimate at multiple random initializations and average the results (Sec. 2.3). Because no parameter updates driven by a task loss are involved, the assessment avoids training any candidate to convergence, which makes configuration screening inexpensive.

## *2.3 Screening physical configurations before training*

We evaluate IDEA on metasurface-based scattering ONNs. As illustrated in Fig. 2(a), we vary the number and size of the trainable design units, hereafter called pixels, each associated with one trainable material variable. In this geometry, these changes also alter the dimensions of the design region and its spatial relation to the input and output ports, which are evenly spaced according to a consistent placement rule; together, they jointly affect optical propagation and coupling. IDEA thus assesses the complete optical system of each candidate configuration, accounting for coupled changes in parameter count, pixel size, and layout. In principle, the same procedure applies to any ONN architecture for which a differentiable forward model and an output probability distribution can be defined.

We first evaluate the effective dimension for Iris classification across combinations of pixel count and pixel size, with the parameter count ranging from 2116 to 5476 and the pixel size from 0.10 to 0.20 μm. To suppress the variability associated with any single initialization, every candidate is assessed with the same protocol: effective dimension is computed at 100 randomly sampled parameter states and arithmetically averaged. Normalizing these means across configurations yields the heatmap in Fig. 2(b), in which lighter cells indicate a higher effective dimension. Effective dimension depends jointly on parameter count and pixel size, and increasing either quantity alone does not necessarily raise it. This is a first indication that, in a physical network, more trainable parameters do not automatically translate into more capacity.

Effective dimension varies nonmonotonically with pixel size. At a fixed parameter count of 4356, for example, it is high near 0.12 μm but decreases markedly at 0.16–0.20 μm. The Fisher eigenvalue distributions in Fig. 2(c) explain this behavior: beyond 0.12 μm, the lower quartile (Q1) shifts toward smaller eigenvalues, whereas the upper quartile (Q3) changes little. Larger pixels therefore weaken the response of the output probabilities along a subset of joint parameter directions, reducing the number of usable degrees of freedom.

Increasing the parameter count, by contrast, yields diminishing returns. Adding trainable parameters generally increases effective dimension, but by progressively smaller amounts: at a pixel size of 0.12 μm, the gains diminish beyond approximately $3.3 \times 10^3$ parameters. Consistently, the principal quantiles of the Fisher spectrum in Fig. 2(d) change little at higher parameter counts, while the lower quartile decreases slightly. Under the specified input ensemble, readout scheme, and assessment resolution, adding parameters beyond this regime therefore yields progressively less capacity.

These results map out the promising regions of the physical design space before any network is trained. For the Iris task, configurations with pixel sizes of 0.10–0.13 μm and approximately $3.3 \times 10^3$ or more trainable parameters are prioritized for training [dashed box in Fig. 2(b)], which narrows the candidate set. We next test whether these predictions hold after training.

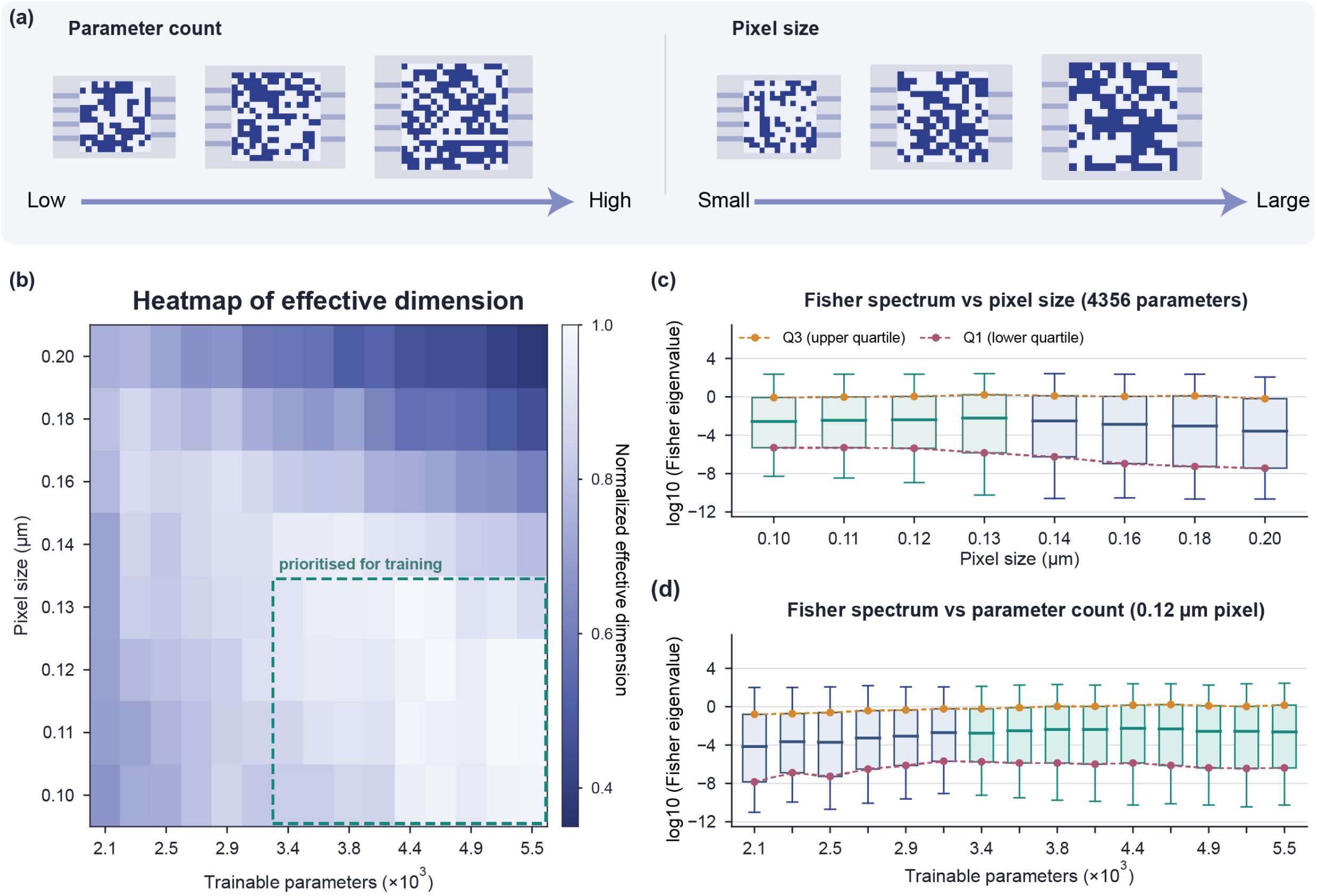

**Fig. 2** Effective dimension maps the physical design space of ONNs before training. (a) The two physical hyperparameters varied in the assessment: parameter pixel count and pixel size. (b) Normalized mean effective dimension for combinations of parameter count and pixel size, with the dashed box marking configurations prioritized for training. (c) Fisher eigenvalue distributions ($\log_{10}$ scale, with dashed lines tracing the upper and lower quartiles Q3 and Q1) for different pixel sizes at a fixed parameter count (4356). (d) Fisher eigenvalue distributions for different parameter counts at a fixed pixel size (0.12 μm).

To test these predictions, we train metasurface-based ONNs with different physical configurations [Fig. 3(a)]. Input features are encoded into the phases of the optical sources, and finite-difference time-domain (FDTD) simulations[50–51] compute the output intensities, which are converted into class probabilities to evaluate the cross-entropy loss. Gradients of this loss with respect to the trainable material parameters iteratively update the network. Supplementary Note 2 details the input encoding scheme, the ONN simulation model, and the numerical settings.

Figures 3(b) and 3(c) present the Iris classification results alongside the pre-training normalized effective dimension (ED). We first vary the parameter count at a fixed pixel size of 0.12 μm. Classification accuracy generally increases as the design grid expands to $56 \times 56$ pixels [Fig. 3(b)], whereas further expansion to $58 \times 58$ and $60 \times 60$ brings no sustained improvement across the shaded saturation plateau. This saturation mirrors the overlaid IDEA assessment, in which the growth of effective dimension slows beyond a $56 \times 56$ grid. Trained performance and effective dimension thus enter diminishing returns in the same parameter regime, an outcome anticipated before any network was trained.

We next fix the grid at $60 \times 60$ pixels and vary the pixel size [Fig. 3(c)]. Classification accuracy remains high and comparable over 0.11–0.13 μm (shaded optimal window). At larger pixel sizes, accuracy fluctuates but generally remains lower, dropping sharply at the largest sizes. This trend agrees with the overlaid IDEA assessment, which predicts that larger pixels reduce effective dimension. Together, the two sweeps show that effective dimension, computed without training, captures how pixel size and parameter count shape trained performance.

To quantify the cost of screening, we compare the runtime of a complete IDEA assessment for one configuration with that of a single ONN training epoch [Fig. 3(d)]. The assessment comprises forward simulation, output-sensitivity calculation, Fisher matrix construction, and effective-dimension computation for 100 random initializations, followed by averaging. Both runtimes are measured on the same platform, equipped with an Intel Core i9-14900HX CPU operating at 2.20 GHz and an NVIDIA GeForce RTX 4060 Laptop GPU. Across all evaluated parameter counts, a complete assessment takes only 3.1%–4.5% of the time required for one training epoch [right axis in Fig. 3(d)], and an even smaller fraction of a full training run, which spans many epochs. IDEA can therefore reduce the number of candidates that require full training, lowering the overall cost of physical-configuration search and paving the way for the efficient design of large-scale ONNs.

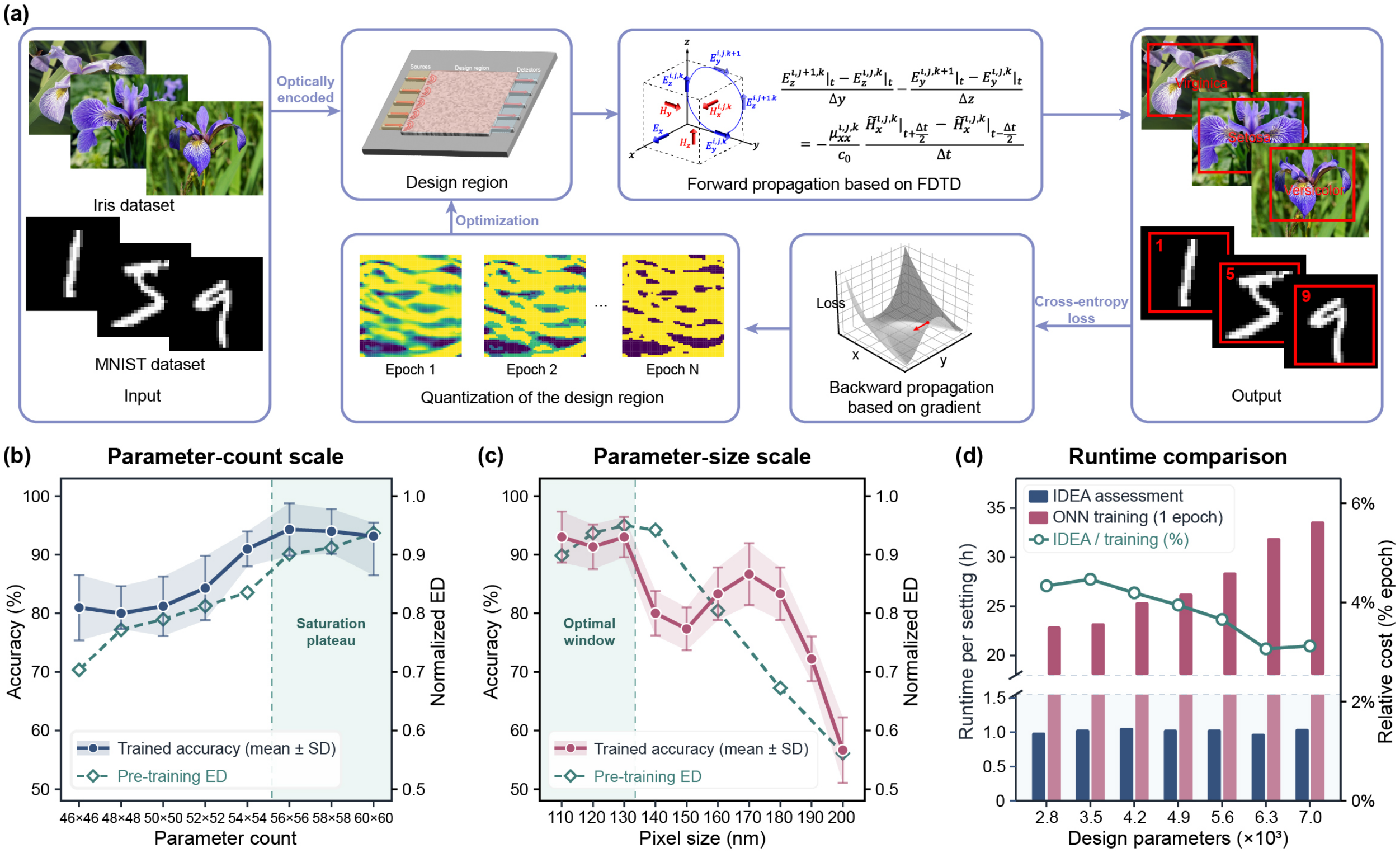

**Fig. 3** Trained ONNs follow the trends anticipated by effective dimension, at a small fraction of the training cost. (a) Training workflow for metasurface-based ONNs. (b) Classification accuracy of trained ONNs and pre-training normalized effective dimension versus parameter count, with the shaded region indicating the saturation plateau. (c) Classification accuracy of trained ONNs and pre-training normalized ED versus pixel size, with the shaded region marking the optimal window. (d) Runtime of a complete IDEA assessment compared with one epoch of ONN training and the corresponding relative cost per training epoch.

## *2.4 Fisher-guided physical pruning after training*

Beyond configuration screening, the same Fisher information exposes parameter redundancy in a trained network. The many small eigenvalues in the Fisher spectra [Figs. 2(c) and 2(d)] correspond to joint parameter perturbations that barely affect the output distribution near the evaluated states, suggesting that part of the physical structure is redundant. Fisher eigenvectors, however, generally involve coordinated changes across many pixels and cannot be mapped directly onto a layout. Translating this redundancy into physical pruning therefore requires an importance measure for the individual pixels of the trained network, which we derive below.

Consider a trained network with a fixed physical configuration, parameters $\boldsymbol{\theta}^*$, and output class probabilities $p_{\boldsymbol{\theta}^*}(k \mid x)$. Whether a pixel can be pruned depends on how strongly modifying it changes the network output. For the same input, the networks before and after pruning produce two sets of class probabilities; if they are similar, the structural change has little effect on the predictive distribution. We quantify this difference with the Kullback–Leibler (KL) divergence,[52] averaged over $B$ evaluation inputs. For small parameter perturbations, a Taylor expansion gives a local approximation in which the first-order term vanishes, because the KL divergence is minimized at zero perturbation, and the leading quadratic term is governed by the Fisher information matrix:[44,53]

$$
\begin{aligned}
&\frac{1}{B} \sum_{b=1}^{B} D_{\mathrm{KL}}\left[p_{\boldsymbol{\theta}^*}(\cdot \mid x_b) \,\|\, p_{\boldsymbol{\theta}^* + \Delta\boldsymbol{\theta}}(\cdot \mid x_b)\right] \\
&\quad = \frac{1}{2} \Delta\boldsymbol{\theta}^{\mathrm{T}} \mathbf{F}(\boldsymbol{\theta}^*) \Delta\boldsymbol{\theta} + \mathrm{o}(\|\Delta\boldsymbol{\theta}\|^2)
\end{aligned}
$$

where $\mathbf{F}(\boldsymbol{\theta}^*)$ is the Fisher information matrix evaluated at the trained parameters as in Sec. 2.2, but without trace normalization. This relation measures the local effect of a parameter perturbation on the output distribution: the quadratic term vanishes along directions in the Fisher null space and remains small for small perturbations along low-eigenvalue directions. Fisher information thus identifies candidate structural changes to which the output is locally insensitive.

We define the importance of pixel $i$ by the corresponding diagonal Fisher entry:

$$
s_i = F_{ii}(\boldsymbol{\theta}^*) = \frac{1}{B} \sum_{b=1}^{B} \sum_{k=1}^{C} p_{\boldsymbol{\theta}^*}(k \mid x_b) \left. \left[ \frac{\partial \log p_{\boldsymbol{\theta}}(k \mid x_b)}{\partial \theta_i} \right] \right|_{\boldsymbol{\theta} = \boldsymbol{\theta}^*}^{2}
$$

where $C$ is the number of classes and $\theta_i$ is the permittivity of design pixel $i$. This score aggregates parameter sensitivity over evaluation inputs and output classes; a larger value indicates that a small change in the pixel permittivity produces a larger local change in the output probabilities. The spectral identity $F_{ii} = \sum_j \lambda_j (\boldsymbol{v}_j)_i^2$ expresses each diagonal entry as a sum of eigenvalues weighted by the squared components of the normalized eigenvectors. The score thus projects the sensitivities of the Fisher eigendirections onto individual pixels, linking the information-geometric description directly to the physical layout. Moreover, it can be computed by accumulating probability-weighted squared gradients of the log output probabilities, without forming or storing the full Fisher matrix.

Physical pruning is implemented by replacing selected Si pixels with the $SiO_2$ background material, in an order set directly by the Fisher importance scores. Mapping the scores back onto the design region yields a spatial importance landscape, and raising the relative importance threshold (denoted by $\gamma$ in Figs. 4 and 5) progressively replaces low-score pixels with the background. The pruned networks are evaluated by forward simulation without retraining, with all retained parameters held fixed.

Figures 4(a)–4(d) present the pruning results for Iris classification. Figure 4(a) shows the trained scattering layout before pruning, and Fig. 4(b) shows the corresponding three-dimensional (3D) pixel-importance landscape and its base projection, together with the $\gamma$ = 40% pruning threshold plane. The importance is markedly nonuniform in space: material at different locations contributes unequally to the task output, providing a spatial basis for selective structural simplification. Figure 4(c) compares Fisher-guided and random pruning. Fisher-guided pruning keeps accuracy close to the unpruned level over a broad range of thresholds; raising the importance threshold $\gamma$ from 0 to 40%, for example, changes the mean accuracy only from approximately 90.97% to 89.98%. Random pruning, by contrast, degrades accuracy rapidly as the removed fraction increases. The layouts in Fig. 4(d) ($\gamma$ = 10%–40%) show the progressive removal of low-importance elements while high accuracy is maintained over this range. At larger thresholds, Fisher-guided pruning also reduces accuracy substantially, indicating that further removal disrupts physical responses essential for classification.

We next apply the method to the MNIST network. Figures 4(e) and 4(f) show the unpruned layout and the 3D pixel-importance landscape, respectively, and Fig. 4(g) reports the classification accuracy after pruning. The MNIST network is more sensitive to pruning than the Iris network:

under Fisher-guided pruning, the mean accuracy decreases from approximately 93.73% before pruning to 89.17% and 76.03% at importance-based pruning ratios of 3% and 5%, respectively. Random pruning, however, degrades accuracy severely even at small removal fractions. Fisher-guided pruning thus retains substantially higher accuracy at low pruning levels, although its performance also deteriorates as more material is removed. The acceptable degree of structural simplification therefore depends on the task, the trained physical response, and the tolerable performance loss.

These results show that the information-geometric assessment in IDEA can guide physical structural simplification. In the metasurface-based networks studied here, pruning reduces the number of silicon elements in the layout. The benefit is expected to be larger for architectures built from discrete photonic components: removing or simplifying low-importance phase shifters or interferometric modules could reduce component count, chip area, tuning power, and calibration overhead, thereby lowering fabrication and testing costs.

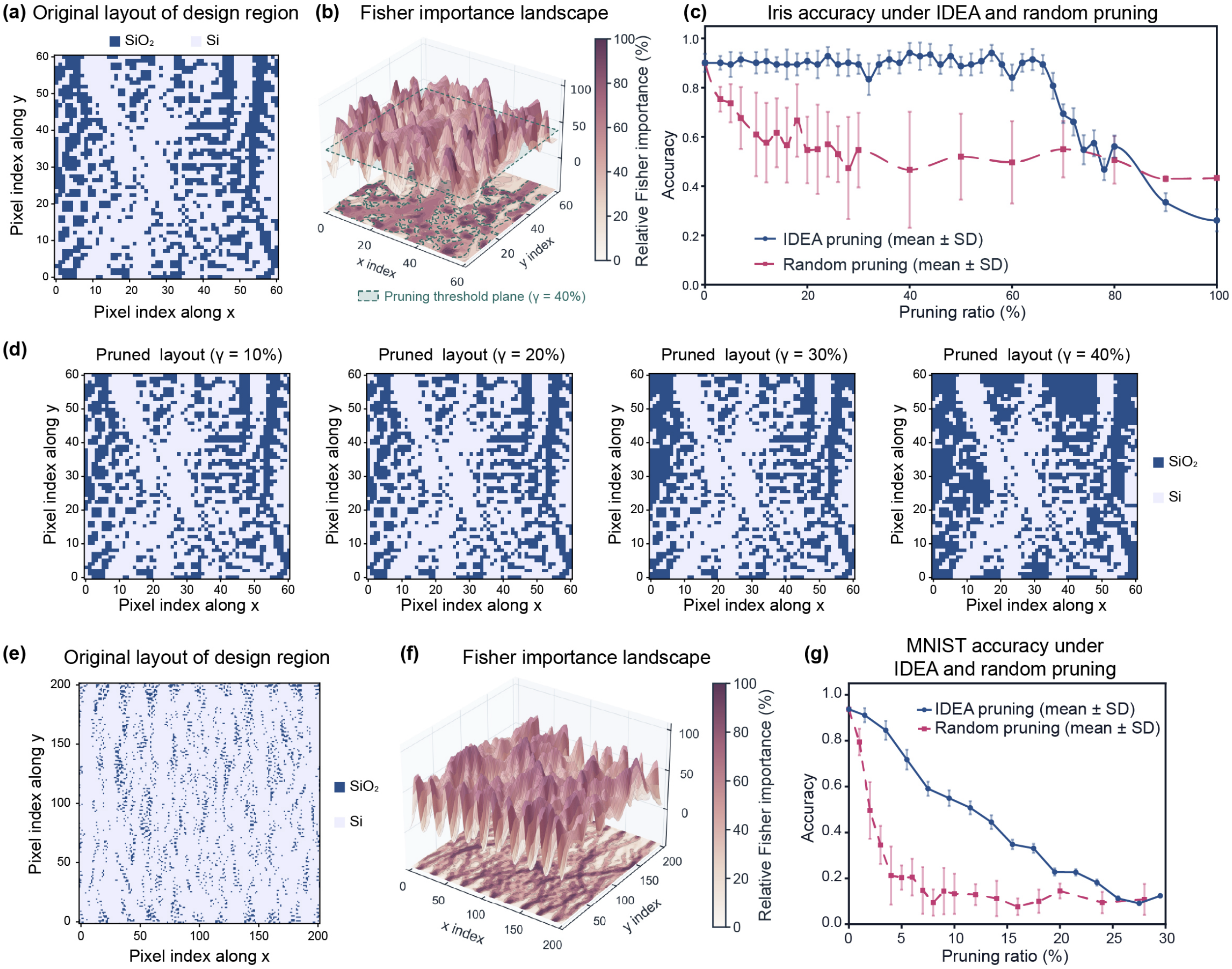

**Fig. 4** Fisher information guides the physical pruning of trained ONNs without retraining. (a) Trained layout of the Iris classifier before pruning. (b) 3D relative Fisher-information-based pixel-importance landscape and base projection of the Iris classifier, with the dashed plane indicating the pruning threshold $\gamma = 40\%$. (c) Iris classification accuracy under IDEA-guided and random pruning versus pruning ratio. (d) Layouts of the Iris classifier at pruning thresholds $\gamma = 10\%$, 20%, 30%, and 40%. (e) Trained layout of the MNIST classifier before pruning. (f) 3D relative Fisher-information-based pixel-importance landscape and base projection of the MNIST classifier. (g) MNIST classification accuracy under IDEA-guided and random pruning versus pruning ratio.

## *2.5 Experimental validation on fabricated silicon photonic chips*

To test IDEA in hardware, we fabricated and characterized ONN chips for Iris classification. The devices adopt the configuration selected by IDEA, namely a pixel size of 120 nm and a $60 \times 60$-pixel design region, corresponding to 3600 trainable parameters. We trained the network within this configuration and converted the optimized material distribution into a fabrication layout.

Figures 5(a) and 5(b) illustrate the input encoding and the optical processing architecture. Iris features are encoded into the phases of the input optical signals and processed by the trained scattering structure. The three output channels correspond to the three Iris classes (Setosa, Versicolor, and Virginica), and each sample is assigned to the class with the highest measured output intensity. Figure 5(c) shows simulated intensity distributions for representative samples of each class, and the micrographs in Figs. 5(d)–5(f) show the overall optical circuit, the input and output connections, and the fabricated pixelated scattering region.

Figures 5(g)–5(j) present the experimental results. Figure 5(g) shows the measured confusion matrix, and Figs. 5(h)–5(j) show normalized output intensities for representative samples of each class; in every example, the target-class channel has the highest intensity. The measured classification accuracy agrees with the simulations, confirming that the IDEA-selected configuration performs as designed in fabricated devices. Supplementary Note 3 details the experimental characterization, including the fabrication platform and the complete measurement setup.

We further fabricated Iris classifiers pruned at importance-based thresholds $\gamma$ of 10%, 20%, 30%, and 40% [Fig. 5(k)]. Each layout was derived from the same trained network by removing pixels according to their Fisher importance scores, without retraining. Across this range, the measured classification accuracy showed no apparent reduction relative to that of the unpruned device.

Together, these measurements validate both stages of IDEA on a fabricated ONN platform. Agreement between simulated and measured performance supports effective-dimension assessment as a guide for physical configuration selection, and the retention of performance after pruning provides experimental evidence that Fisher information correctly identifies structural redundancy. IDEA thus translates information-geometric assessment into manufacturable, experimentally verified photonic designs.

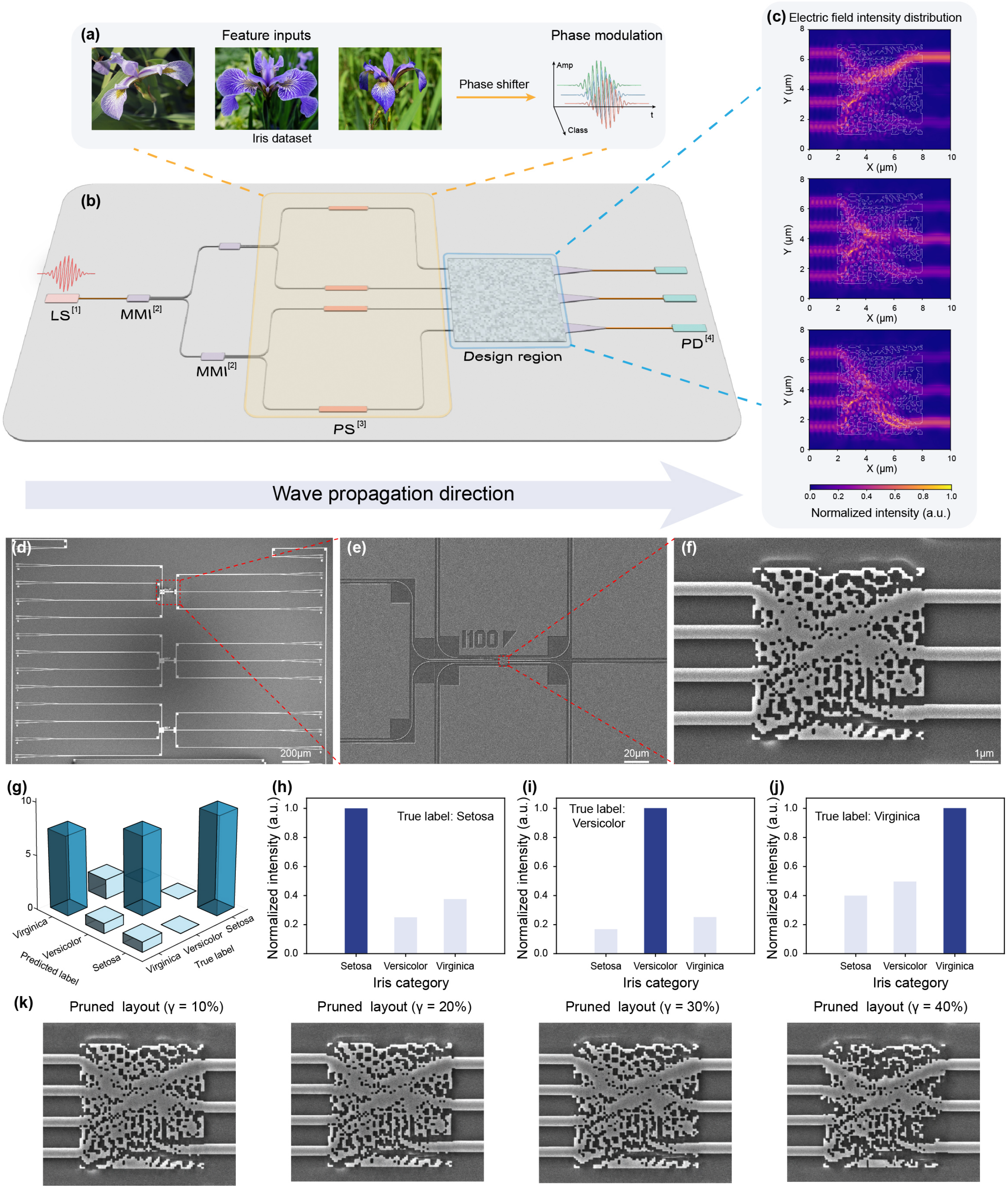

**Fig. 5** Fabricated silicon photonic chips validate IDEA-guided configuration selection and pruning. (a, b) Schematic of the on-chip metasurface-based ONN, illustrating input phase encoding (a) and the optical circuit (b; LS, laser source; MMI, multimode interferometer; PS, phase shifter; PD, photodetector). (c) Simulated normalized optical intensity distributions for Iris classification. (d −

f) Micrographs of the fabricated ONN. (g) Measured confusion matrix of the Iris classifier. (h − j) Measured normalized output-port intensities for representative samples of the three Iris classes. (k) Micrographs of fabricated ONNs at pruning thresholds $\gamma$ = 10%, 20%, 30%, and 40%.

# 3 Discussion and Conclusion

The central message of this work is that the computational capacity of an ONN is governed not by its nominal parameter count but by the number of independent, distinguishable responses that its physical configuration allows, and that this quantity can be assessed before any training takes place. In the scattering networks studied here, pixel size, parameter count, and the accompanying layout changes jointly shape optical propagation and coupling. Effective dimension captures the resulting usable degrees of freedom through distinguishable output responses, so configuration assessment naturally accounts for both parameter count and propagation physics. Unlike capacity analyses based on the dimensionality of the linear transformations realizable by diffractive networks,[34,35] effective dimension is evaluated on the complete physical model, including intensity detection, readout, and the input distribution of the task.

IDEA also complements recent efforts to evaluate optical and physical hardware without full training. Training-free proxies have been used to search photonic tensor-core topologies[54] and to estimate the accuracy attainable under physical size constraints,[55] and task-conditioned and dimensionality-based metrics have been proposed to predict the performance of fiber- and laser-based physical neural networks.[56,57] Effective dimension itself has recently been evaluated for photonic quantum neural networks.[58] IDEA differs from these approaches in three respects: it is grounded in the Fisher information geometry of the complete physical model; it targets the trainable degrees of freedom of an inverse-designed device and the fabrication parameters that define them; and the same Fisher information drives both configuration screening and post-training physical pruning, complementing lottery-ticket- and sparsity-based pruning of photonic networks.[59,60]

The two stages of IDEA draw on the same Fisher information but serve complementary design objectives. Before training, the effective dimension of the trace-normalized Fisher spectrum measures how sensitivity is distributed across independent response directions, providing a basis for ranking candidate configurations. After training, the diagonal Fisher entries measure the local sensitivity to the material parameter of each pixel, identifying candidates for structural simplification. By concentrating full training on promising configurations, IDEA reduces repeated training during design-space exploration; the actual savings depend on the cost of the sensitivity assessment, the sampling budget, and the number of full training runs avoided.

The numerical and experimental results establish IDEA as a practical bridge between physical design decisions and the computational behavior of ONNs. By assessing candidate configurations before training, IDEA provides quantitative guidance at the very stage at which design choices would otherwise require repeated, computationally expensive optimization. At less than 5% of the cost of a single training epoch, the assessment makes it practical to explore many design alternatives and to concentrate training effort on the most promising ones. After training, Fisher-based sensitivity analysis identifies structural elements whose removal simplifies the physical layout, with performance retained at modest pruning ratios without retraining, as confirmed on fabricated classifiers. Together, these capabilities answer two complementary design questions within a single framework: where additional degrees of freedom pay off, and where existing ones can be removed.

Three aspects define the present scope of IDEA. First, effective dimension is evaluated locally, at untrained parameter states and under a specified input ensemble, readout scheme, and assessment resolution; it is therefore designed to rank configurations rather than to predict absolute accuracy. Second, the pixel-level importance score relies on a local quadratic approximation and on the diagonal Fisher entries, which neglect the coupling between pixels captured by the off-diagonal terms; its reliability accordingly decreases at large pruning ratios, as observed for the MNIST network. Third, the present validation focuses on metasurface-based scattering ONNs and two classification tasks. Each of these aspects points to a natural extension of the framework rather than to a fundamental limitation.

Because the formulation requires only a differentiable physical model and a well-defined output probability distribution, IDEA is not tied to the scattering platform studied here. It can be applied directly to diffractive networks,[10] Mach–Zehnder interferometer (MZI) meshes,[15,61] microring-resonator-based ONNs,[62] and other architectures; validating configuration screening and pruning across these platforms will establish the generality of the framework. A second direction is to incorporate fabrication constraints and hardware resource requirements into the assessment.[40,63] Including fabrication variations, optical loss, and readout noise[64] in the physical model would allow configuration screening to account for practical operating conditions alongside response capacity. More broadly, because the same reasoning applies to any trainable physical system whose response can be cast as a probability distribution,[7] we anticipate that information geometry will serve as a general design principle for physical neural networks, shifting their development from train-and-compare toward assess-then-train.

## Disclosures

The authors declare no conflicts of interest.

## Code and Data Availability

The data and code that support the findings of this article are available from the corresponding author upon reasonable request.

## Acknowledgments

Supported by the National Natural Science Foundation (U25A6021, 92580209, U20A20168) of China, the National Key R&D Program (2022YFB3204100, 2021YFC3002200), the Research Fund from Tsinghua University Initiative Scientific Research Program, and a grant from the Guoqiang Institute, Tsinghua University.